\documentclass[lettersize,journal]{IEEEtran}
\usepackage{shortcuts}
\usepackage{diagbox}
\usepackage{multirow}
\usepackage{amsthm,amsmath,amssymb}
\usepackage{mathrsfs}
\usepackage[justification=centering]{caption}
\usepackage{graphicx} 
\usepackage{tabularx}
\usepackage{multirow}
\usepackage{adjustbox}
\usepackage{bbding}
\usepackage{makecell}
\usepackage{placeins}
\usepackage{hyperref}

\title{Graphs Gossip: Structural Privacy Leakage in Federated Graph Neural Networks}

\author{
    GUIZHEN YANG \\
    Deakin University, Australia \\
    guizhen.yang@deakin.edu.au
}

\date{}
\date{June 2024}

\begin{document}
\maketitle
\begin{abstract}
Federated Graph Neural Networks (FedGNNs) have emerged as a promising paradigm for enabling collaborative graph learning across decentralised data sources without directly exposing raw data. While significant efforts have been devoted to improving their utility and incorporating standard privacy-preserving techniques, we argue that a deeper, structural sensitive privacy is emerging induced by the interplay between GNN-specific characteristics (e.g., message passing, structural dependencies, homogeneity, heterogeneity) and the federated scenarios.

In this paper, we highlight a underexplored dimension of privacy risks in FedGNNs, focusing on how the GNN-specific characteristics can inadvertently leak sensitive  structural and semantic information. We first analyse how GNN-specific characteristics manifest in federated graph learning. Then, we discuss the new attack surfaces and privacy issues introduced by the evolution of GNN-specific characteristics in FedGNNs under various federated settings.
Finally, we review existing defense strategies on privacy-preserving in FedGNNs and discuss open challenges and future research directions.
\end{abstract}

\begin{IEEEkeywords}
 Federated graph neural networks, privacy issue, graph structures, homogeneous graph, heterogeneous graph, message passing mechanism.   
\end{IEEEkeywords}

\section{Introduction}
\label{sec:Intr}
Graph Neural Networks (GNNs)~\cite{scarselli2008graphnerualnetwork,hamilton2017Graphsage,zhou2020graph} have emerged as a powerful deep learning paradigm for modelling graph structural data, achieving impressive success in a wide range of real-world applications, such as social networks~\cite{zhang2022robust}, recommendation systems~\cite{fan2019graph,wu2022graph}, healthcare~\cite{zheng2022multi}, and financial systems~\cite{kurshan2020financial,bi2022company, xiang2022temporal}. Despite GNNs' advancements, GNNs still face key challenges related to data silos and privacy concerns. In many graph structural domains, data are distributed across multiple organisations and cannot be easily centralised due to privacy regulations and competitive concerns. 

For examples, in biomedical research, data are naturally partitioned across hospitals and research institutions, and cannot be freely centralised due to patients' private history record~\cite{yue2020graph,zhang2021graphbio}. In financial sectors, banks often build fraud detection models, but typically only have access to transaction data within their own customer base~\cite{cheng2020graph}. Similarly, pharmaceutical companies usually store limited and confidential chemical interaction graphs within isolated laboratories~\cite{rohani2019drug,xiong2021graph}. These barriers significantly restrict centralised GNN training and hinder collaborative knowledge extraction from graph data. 

Federated learning (FL)~\cite{mcmahan2017communication,kairouz2021advances} offers a promising decentralised framework that allows multiple data owners to collaboratively train a shared model under a central server without sharing raw data. To overcome the limitations of centralised GNN training, federated graph neural networks (FedGNNs)~\cite{wang2022graphfl} have been proposed, which apply FL to graph-based learning to enable privacy-aware representations learning over distributed graph data. Recent studies on FedGNNs have focused on decentralised optimisation~\cite{he2022spreadgnn,liu2022federated,wang2023automated,meng2025tackling}, communications efficiency~\cite{meng2021cross,zheng2021asfgnn,xie2021federated, yao2023fedgcn}, and privacy-preserving technologies~\cite{wu2022federated,chen2020vertically,yan2024federated}. 

Although FedGNNs have the advantages of keeping graph data locality, FedGNNs still follows standard FL protocol, which involves sharing the training global model parameters among participants. These shared global model parameters encapsulate the knowledge learned from local data in each training iteration, and thus may inadvertently leak sensitive information through parameter updates~\cite{kaissis2020secure,nasr2019comprehensive,melis2019exploiting}. 

Moreover, the success of GNNs relies on the message-passing mechanism, wherein node representations are iteratively updated by recursively aggregating the information from their neighbours. With this mechanism, node representations can capture node features, information of neighbours and graph structure, which may be vulnerable to adversaries to steal private data information (e.g., users' attribute information and friendship information in social network)~\cite{duddu2020quantifying,zhan2023measuring,zhao2023unveiling, dai2024comprehensive,yuan2024unveiling,zhuang2024unveiling}. Because node representations may unintentionally encode sensitive user attributes and relational structures, making them vulnerable to inference attacks (e.g., link inference attacks~\cite{he2021stealing,wu2022linkteller}, attribute inference attacks and property inference attacks~\cite{zhang2021graph}).

In federated graph learning, the risk of privacy leakage are further amplified. Nodes are located across multiple clients with connected by potential cross-client edges and intra-client edges~\cite{yao2023fedgcn,yao2024fedgraph}. For nodes connected through cross-client edges, representation updates are aggregated the information of node features, information of neighbours and graph structure from both cross-client edges and intra-client edges~\cite{zhong2024spreadfgl,guo2024hifgl} by message-passing mechanisms. This cross-client message passing extends the attack surface of private information, which adversaries not only can infer sensitive data from local subgraphs, but they may also compromise the confidentiality of neighbouring clients' data through indirect aggregation effects. 

Therefore, it is essential to understand how GNN-specific characteristics, such as message passing mechanism, graph structural dependency, and homogeneous or heterogeneous graphs, evolve under FL and contribute to new attack surfaces and privacy leakage. However, to the best of our knowledge, this significant dimension of privacy risk in FedGNNs has not been systematically analysed before. In this paper, we aim to comprehensively discuss this underexplored problem, and analyse how the GNN-specific characteristics manifest in federated scenarios and amplify structural inference threats. 

In summary, our main contributions are:
\begin{itemize}
    \item We provide a perspective on FedGNN privacy that goes beyond local data protection, focusing on the structural and relational inference risks induced by GNN-specific characteristics in federated settings.
    \item We analyse how key GNN-specific characteristics interact with the FL protocols and induced privacy threats.
    \item We review existing privacy-preserving techniques on GNNs and FedGNNs and outline open research directions to further understand that safeguarding FedGNNs' privacy disclosure is significant to implement. 
\end{itemize}

\begin{table*}[]
\centering
\caption{Summary of survey work on GNNs and FedGNNs. }
\begin{adjustbox}{max width=\textwidth}
\begin{tabular}{llm{3cm}lm{5cm}lm{3cm}}
\hline
Scope & Work & Privacy & Attack Type & GNN-characteristics Discussed & Evolution in FedGNN & Defense \\ \hline
\multirow{9}{*}{GNN}  & ~\cite{wu2020comprehensive} & \XSolidBrush  & \XSolidBrush & Analyse GNN types but not analyse their privacy implications & \XSolidBrush & No privacy-specific defence \\ \cline{2-7} 
    & ~\cite{zhou2020graph}  &  \XSolidBrush & \XSolidBrush & Analyse GNN types but not analyse their privacy implications & \XSolidBrush & \XSolidBrush\\ \cline{2-7} 
    & ~\cite{yuan2022explainability} & \XSolidBrush & \XSolidBrush & Discusses GNN interpretability methods & \XSolidBrush & \XSolidBrush \\ \cline{2-7} 
    & ~\cite{zheng2022graph} & \XSolidBrush & \XSolidBrush & Discusses heterophily-specific challenges & \XSolidBrush & \XSolidBrush \\ \cline{2-7} 
    & ~\cite{zhou2022graph} & \Checkmark & \XSolidBrush & Categories GNN architectures & \XSolidBrush & Mentions robustness and generalisation \\ \cline{2-7} 
    & ~\cite{waikhom2023survey} & \Checkmark & \XSolidBrush & \XSolidBrush & \XSolidBrush & \XSolidBrush \\ \cline{2-7} 
    & ~\cite{kakkad2023survey} & Mentions but no induced by GNN & \XSolidBrush & \Checkmark & \XSolidBrush & Discusses strategies for improving GNN explainability not privacy-preserving \\ \cline{2-7} 
    & ~\cite{vatter2023evolution} & Mentions privacy concerns in contexts & \Checkmark & \XSolidBrush & \XSolidBrush & \XSolidBrush \\ \cline{2-7} 
    & ~\cite{zhang2024survey} & \Checkmark & \Checkmark & \Checkmark & \XSolidBrush & Differential Privacy \\ \hline
\multirow{7}{*}{FedGNN} & GraphFL~\cite{wang2022graphfl} & Discusses privacy-induced by FL settings & \XSolidBrush & Graph structure dependency & Explores in a FL setup not induced by GNN & Model aggregation \\ \cline{2-7} 
    & FedGraphNN~\cite{he2021fedgraphnn} & Discusses privacy-induced by FL settings & \XSolidBrush & Privacy-induced by FL & Explores in a FL setup not induced by GNN & Model aggregation \\ \cline{2-7} 
    & SpreadGNN~\cite{he2021spreadgnn} & Discusses privacy-induced by FL settings & \XSolidBrush & Privacy-induced by FL & Explores in a FL setup not induced by GNN & Model aggregation \\ \cline{2-7}
    & ~\cite{liu2022federatedoverview} & Discusses privacy-induced by FL settings & \XSolidBrush & Decentralised learning in FedGNN & Model robustness  & Model aggregation, Differential privacy \\ \cline{2-7}
    & ~\cite{fu2022federated} & Discusses decentralised settings & \XSolidBrush & Heterogeneity & Model robustness & Model aggregation, Differential privacy \\ \cline{2-7}
    & ~\cite{wu2022federated} & Discusses privacy-induced by FL settings & \XSolidBrush & Message passing & Explores in a FL setup not induced by GNN & Model aggregation, Differential privacy \\ \cline{2-7}
    & \textbf{Ours} & \Checkmark & \Checkmark & Client-side and server-side attacks with classifying by attacker knowledge (black-box, gray-box, white-box) &  \Checkmark & \Checkmark \\ \hline
\end{tabular}
\end{adjustbox}
\label{tab:surSum}
\end{table*}

\section{}

\section{Preliminary}
\label{sec:Pre}
\subsection{Graph Neural Network}
Graph neural networks (GNNs) are a class of deep learning models designed to learn graph data~\cite{scarselli2008graphnerualnetwork,hamilton2017Graphsage,zhou2020graph}. GNNs utilise graph structure, node features, and message passed from the node's neighbourhoods to learn a representation vector of a node or an entire graph for prediction.
In this section, we introduce the basic notions and general architectures of GNNs.

A graph $G = (V, E, X)$ consists of a set of vertices $V$, edges $E$ and node features $X$, where $|V|$ and $|E|$ denote the number of vertices and edges, respectively. A graph dataset is $D=(G,Y) = ((V,E,X),Y)$. GNNs are applied to various downstream tasks, such as node-level tasks for node classification, GNNs learn a node representation $\mathbf{z}_v$ (i.e., node embedding) for node $v$. Then, the representation is used for different predictions. 

\begin{figure}[h]
    \centering
    \includegraphics[width=\linewidth]{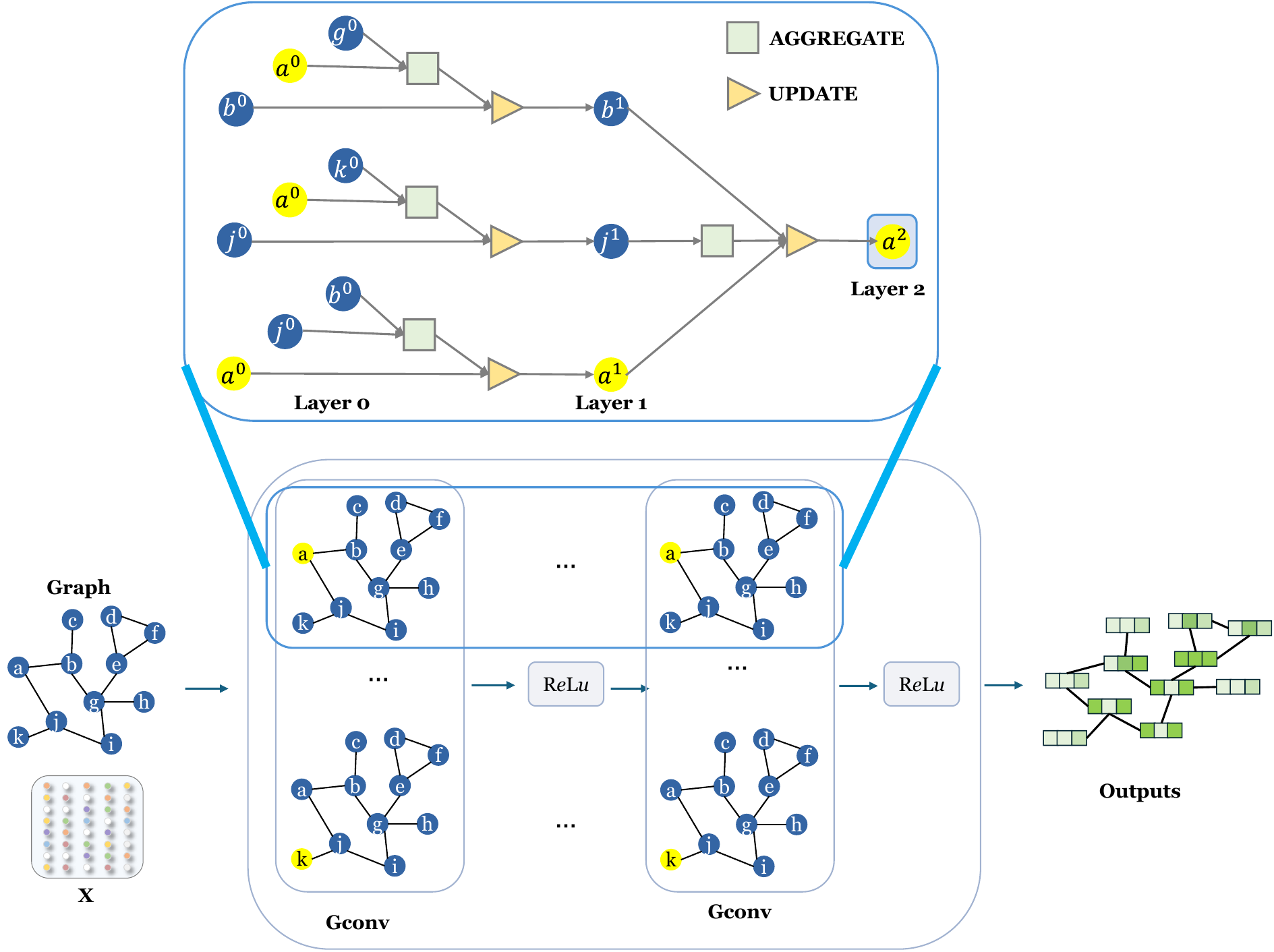} 
    \caption{A ConvGNN with multiple graph convolutional layers (2 layers in case). A graph convolutional layer encapsulates each node's hidden representation by aggregating feature information (i.e., x) from its neighbours. After feature aggregation, a non-linear transformation is applied to the resulted outputs. By stacking multiple layers, the final hidden representation of each node receives messages from a further neighbourhood.}
    \label{fig:GNNs}
\end{figure} 

As illustrated as in Fig.~\ref{fig:GNNs}, GNNs recursively aggregate and transfer the message of neighbours into the node's representation, which also encode graph structure directly into the model. Basically, a GNN has $L$ layer graph convolution layers that iteratively update node representation vector for node $v$ by aggregating and transferring the message or node features of neighbours. Formally, each graph convolution layer $l$ of a GNN model obeys the following propagation rule to aggregate and transfer the neighbouring messages and features: 

\begin{center}
\begin{align}
\label{al:agg-1}
\mathbf{m}_v^{(l)} &= \operatorname{AGG}(\{\operatorname{M}(\mathbf{h}_v^{(l-1)}, \mathbf{h}_u^{(l-1)}, x): u \in N_v\}), \\
\mathbf{h}_v^{(l)} & = \operatorname{U}(\mathbf{h}_v^{(l-1)}, \mathbf{m}_v^{( l)}), 
\end{align}
\end{center}
where $\mathbf{m}_v^{(l)}$ is message that aggregate and transfer from node $v$ feature at layer $l-1$ and its neighbours at layer $l-1$. $\mathbf{h}_v^{(l)}$ is the representation of node $v$ after $l$ iterations. $\mathbf{h}_v^{(0)}$ is the initialised as node $v$ feature. $\operatorname{M}(\cdot)$ is the message generation function that takes the hidden state $\mathbf{h}_v^{(l-1)}$ of node $v$, its neighbouring hidden states $\mathbf{h}_u^{(l-1)}$ at previous layer $l-1$ and node features $x$ as inputs to collect and propagate neighbouring messages.

$N_v$ is the set of neighbours of node $v$. $\operatorname{AGG}(\cdot)$ is an aggregation function, which can involve operations like sum, mean, or max to aggregate messages from the neighbours and its messages. The update function $\operatorname{U}(\cdot)$ then applies an activation and transformation to update the node's representation $\mathbf{h}_v^{(l)}$. This phase is the general process that used for all graph data tasks.

For the aggregation function $\operatorname{AGG}(\cdot)$, different GNN architectures propose different $\operatorname{AGG}(\cdot)$. Bellow are some commonly used GNN architectures: 
In the pooling variant of GraphSage~\cite{hamilton2017Graphsage}, $\operatorname{AGG}(\cdot)$ is defined as  
\begin{equation}
\mathbf{m}_v^{(l)} = \operatorname{MAX}(\{\operatorname{ReLU}(W\cdot(\mathbf{h}_u^{(l-1))}, x): u \in N_v\}),
\end{equation}  
where $W$ is a learnable matrix, and $\operatorname{MAX}$ represents an element-wise max-pooling.  

Graph convolution networks (GCN)~\cite{kipf2016semi} use the element-wise $\operatorname{MEAN}$ pooling:  
\begin{equation}
\mathbf{m}_v^{(l)} = \operatorname{ReLU} \left( W\cdot\sum_{u \in N_v \cup \{ v \}} \frac{\mathbf{h}_u^{(l-1)}}{\sqrt{d_u d_v}} \right),
\end{equation}  
where $d_u$ and $d_v$ are the degrees of nodes $u$ and $v$, respectively.  

Graph attention networks (GAT)~\cite{velickovic2017graph} introduce an attention mechanism, where the aggregation function is defined as:  
\begin{equation}
\mathbf{m}_v^{(l)} = \sigma \left( \sum_{u \in N_v \cup \{ v \}} \alpha_{vu}\cdot W\cdot\mathbf{h}_u^{(l-1)} \right),
\end{equation}  
where the attention coefficient $\alpha_{vu}$ is computed as
\begin{equation}
\alpha_{vu} = \frac{\exp \left( \operatorname{ReLU} (a^T [W\cdot\mathbf{h}_v^{(l-1)} || W\cdot\mathbf{h}_u^{(l-1)}]) \right)}{\sum_{u \in N_v \cup \{ v \}} \exp \left( \operatorname{ReLU} (a^T [W\cdot\mathbf{h}_v^{(l-1)} || W\cdot\mathbf{h}_u^{(l-1)}]) \right)}.
\end{equation}  

Graph isomorphism networks (GIN)~\cite{xu2018powerful} propose the $\operatorname{SUM}$ aggregation function:  
\begin{equation}
\mathbf{m}_v^{(l)} = \operatorname{MLP} \left( (1 + \epsilon) \mathbf{h}_v^{(l-1)} + \sum_{u \in N_v} \mathbf{h}_u^{(l-1)} \right),
\end{equation}  
where $\operatorname{MLP}$ is a multi-layer perceptron and $\epsilon$ is either a learnable parameter or a fixed scalar.

\subsection{Federated graph neural network}
\begin{figure*}[ht]
    \centering
    \includegraphics[width=\linewidth]{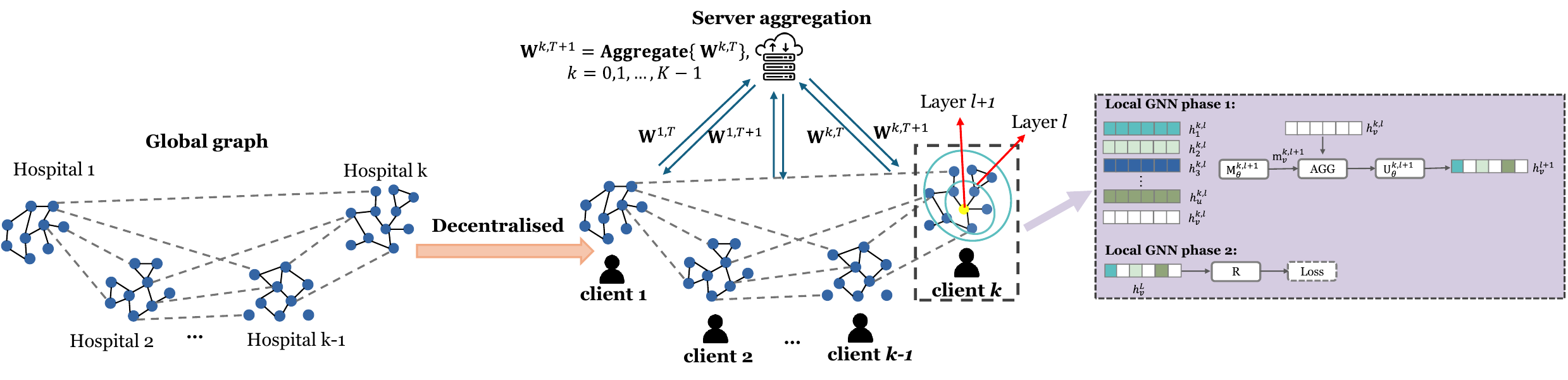} 
    \caption{The illustration of formulation of FedGNN. Assume there is a hospital system under FedGNN architecture. In the global graph, nodes represent patients, with solid lines denoting intra-hospital patient relationships and dotted lines representing inter-hospital patient relationships. Each hospital trains a local GNN model that contributes to the federated learning process coordinated by the medical administration centre.}
    \label{fig:FedGNNs}
\end{figure*}

In FedGNNs~\cite{wang2022graphfl,he2021fedgraphnn,he2021spreadgnn}, there are $K$ clients, and each client $k$ has its own dataset $D^{(k)} = (G^{(k)}, Y^{(k)})$, where $D^{(k)}$ is a partition of the entire graph dataset $D = (G, Y)=((V, E, X), Y)$ and $G^{(k)} = (V^{(k)}, E^{(k)}, X^{(k)})$ is the graph(s) in $D^{(k)}$ with vertex, edge, and node feature sets. $Y^{(k)}$ is a set of labels of $G^{(k)}$. FedGNN primarily consists of local client GNN training and federated server optimisation, illustrated as in Fig.~\ref{fig:FedGNNs}. Each client performs a GNN model to collaboratively train a global model without necessarily revealing their graph datasets. The local client GNN training process includes two stages: message passing and readout.

\textbf{Local GNN phase 1: Message Passing.} The message passing phase consists of two steps. \textbf{Step 1} is the message generation, which the model gathers and transforms the neighbours' messages (i.e., representations based on structure information and nodes' features). \textbf{Step 2} is the aggregation, which the GNN applies a neighbours' aggregation strategy to iteratively updates the node's message (representation) by by aggregating messages from its neighbours. After $l$ iterations of aggregation, a node's message $\mathbf{h}_v^{(k, l)}$ (i.e., representation) captures both structure and feature information from its $l$-hop neighbours~\cite{scarselli2008graphnerualnetwork, hamilton2017Graphsage}. For client $k$ and layer $l$ ($l \in L$), an $L$-layer of the GNN message passing neural network can be defined as,
\begin{center}
\begin{align}
\label{al:agg-1}
\mathbf{m}_v^{(k, l)} &= \operatorname{AGG}(\{\operatorname{M}(\mathbf{h}_v^{(k,l-1)}, \mathbf{h}_u^{(k,l-1)}, x): u \in N_v\}), \\
\mathbf{h}_v^{(k, l)} & = \operatorname{U}(\mathbf{h}_v^{(k,l-1)}, \mathbf{m}_v^{(k, l)}), 
\end{align}
\end{center}
where $\mathbf{m}_v^{(k, l)}$ is message that aggregate from node $v$ feature at layer $l-1$ and its neighbours at layer $l-1$. $\mathbf{h}_v^{(k, l)}$ is the representation of node $v$ after $l$ iterations on client $k$ and $\mathbf{h}_v^{(k, 0)}$ is the initialised as node $v$ feature in client $k$. $\operatorname{M}(\cdot)$ is the message generation function that takes the hidden state $\mathbf{h}_v^{(k,l-1)}$ of node $v$, its neighbouring hidden states $\mathbf{h}_u^{(k,l-1)}$ at previous layer $l-1$ and node features $x$ as inputs to collect and propagate neighbouring messages.

$N_v$ is the set of neighbours of node $v$. $\operatorname{AGG}(\cdot)$ is an aggregation function, which can involve operations like sum, mean, or max to aggregate messages from the neighbours and its messages. The update function $\operatorname{U}(\cdot)$ then applies an activation and transformation to update the node's representation $\mathbf{h}_v^{(k, l)}$. This phase is the general process that used for all graph data tasks.

\textbf{Local GNN phase 2: Readout.} 
Once the message passing is complete, the readout phase learn the final node representation used for prediction. For the node classification task, after propagating through an $L$-layer GNN, the final node representation $\mathbf{z}_v^{(k, L)}$ is used:
\begin{center}
\begin{align}
\label{al:readout}
\mathbf{h}_v^{(k, L)} & = \mathbf{h}_v^{(k, l)} / \Vert \mathbf{h}_v^{(k, l)}  \Vert_2 , \forall l \in [L], v \in V^{(k)}  \nonumber \\
\mathbf{z}_v^{(k, L)} & = \mathbf{h}_v^{(k, L)}, \nonumber \\
\hat{y}_v^{(k)} & = \operatorname{R}(\mathbf{z}_v^{(k, L)}| v \in V^{(k)}),
\end{align}
\end{center}
where $R(\cdot)$ is the readout function that can be a simple permutation invariant function like summation, or a pooling function for graph-level tasks. 

\textbf{Federated GNN phase 3: Global Aggregation} To formulate FedGNNs based on FL settings and GNN, we define the overall learnable parameters in the GNNs: $\mathbf{W} = \{\operatorname{M}, \operatorname{U}, \operatorname{R}\}$. The optimisation problem of FedGNNs is,
\begin{center}
\begin{align}
\label{al:fedgnns}
    \min_{\mathbf{W}} \mathcal{L}(\mathbf{W}) &= \min_{\mathbf{W}}\sum_{k=1}^n \frac{N^{(k)}}{N} \cdot \mathcal{L}^{(k)}(\mathbf{W}), \nonumber \\
    \mathcal{L}^{(k)}(\mathbf{W}) &= \frac{1}{N_{(k)}} \sum_{i \in N_{(k)}} \ell(\mathbf{W};x_i^{(k)},G^{(k)}, y_i^{(k)}), 
\end{align}
\end{center}
where $\mathcal{L}(\mathbf{W})$ is the loss function of the global GNN model. $\mathcal{L}^{(k)}(\mathbf{W})$ is the local loss function on client $k$. $N^{(k)}$ is the local data size of the client $k$.

\section{Threat Model}
\subsection{Attack Goal}
Based on attack target, adversaries launch various attacks to reveal private information, which can be categorised as: 
\begin{itemize}
    \item \textbf{Membership inference attack (MIA):} the goal is to infer whether a specific samples are part of model training dataset~\cite{salem2018ml,carlini2022membership, chen2022amplifying, wu2021adapting}. 
    \item \textbf{Link inference attack (LIA):} LIA aims to infer whether a link exists between two nodes, such as inferring relationships between users in social networks. By leveraging similarity of node embeddings, nodes' posteriors, adversaries can predict existence of links even if the graph structure is hidden~\cite{he2021stealing, wu2022linkteller, meng2023devil}.  
    \item \textbf{Attribute inference attack (AIA):} AIA focuses on stealing sensitive attributes of nodes, such as a user’s gender, income, or age. Since GNNs aggregate information from neighbouring nodes, an adversary can infer missing attributes based on learned representations and propagation patterns~\cite{meng2023devil}.  
    \item \textbf{Property inference attack (PIA):} An adversary thieves global graph-level properties, such as the total number of nodes, edges, graph density, or community structures. These attacks exploit how GNNs encode graph-wide statistics, allowing adversaries to extract insights about the overall structure of the target graph~\cite{zhang2022inference}.  
    \item \textbf{Graph reconstruction attack (GRA):} This attack reconstructs a graph that has similar structural properties (e.g., degree distribution, local clustering coefficient, and feature distribution) with the target graph. Adversaries use learned representations, model outputs, or gradients to steal the original graph structure~\cite{zhang2022inference}.  
    \item \textbf{Model stealing attack (MSA):} MSA's goal is to extract a surrogate model that mimics the behaviour of the target model, compromising its intellectual property and confidentiality. Adversaries train a shadow GNN using observed inputs and outputs to approximate the target model’s decision boundaries and internal representations.  
\end{itemize}
We summarise existing privacy threats on GNNs as illustrated in Table.~\ref{tab:methods_summary}

\begin{table*}[h]
    \centering
    \caption{Summary of Privacy issues, Methods and the explanation Characteristics. \\ NOTE: \textbf{Observation: } Black-box (BA), Gray-box (GB), White-box (WB); \textbf{Knowledge: } Node features (NF), Graph features (GF), Partial graph (PG), Shadow dataset (SD), Auxiliary nodes (AN); \textbf{Model:} active attack (AA), positive attack (PA); \textbf{Level:} Node-level (NL), Edge-level (EL), Graph-level (GL); \textbf{Task: } Node classification (NC), Graph classification (GC); \textbf{GNN-Induced: } Graph-structured Data Dependency (GSDD), Message Passing (MP), Homogeneity (HOMO), Metapath Heterogeneity (MH); \textbf{Phase:} training phase (TP), inferring phase (IP)}
    \begin{adjustbox}{max width=\textwidth}
    \begin{tabular}{l l l l c c c c c}
        \hline
        \multirow{2}{*}{Methods} & \multirow{2}{*}{Category} & \multirow{2}{*}{Methodology} & \multicolumn{6}{c}{Adversaries} \\ \cline{4-9}
        & & & Knowledge & Assumption & Model & Level & Task & GNN-induced \\
        \hline 
        \makecell[l]{He et al.~\cite{he2021node} \\ Wu et al.~\cite{wu2021adapting}\\ Conti et al.~\cite{conti2022label} \\ Olatunji et al.~\cite{olatunji2021membership}} & MIA & \makecell[l]{Surrogate-based (Posteriors)\\ (non-)Surrogate-based (Confidence scores/Threshold) \\ Surrogate-based (Predicted label) \\ Surrogate-based (Posteriors)} & \makecell[l]{BA \\ BA \\ BA \\BA} & \makecell[l]{NF, PG, SD \\ SD\\NF, PG, SD \\SD} & \makecell[l]{PA \\ PA \\PA \\PA} & \makecell[l]{NL \\ GL \\ NL \\NL} & \makecell[l]{NC \\ GC \\NC \\NC} & \makecell[l]{---\\ --- \\--- \\---} \\ 
        \hline
        \makecell[l]{LSA~\cite{he2021stealing} \\ Linkteller~\cite{wu2022linkteller} \\ VertexSerum~\cite{ding2023vertexserum} \\ GNNBleed~\cite{song2023gnnbleed} \\ Zhang et al.~\cite{zhang2023demystifying} \\ Wu et al.~\cite{wu2024link} \\Devil in disguise~\cite{meng2023devil} \\ LinkThief~\cite{zhang2024linkthief}} & LIA & \makecell[l]{Similarity-based \& Surrogate-based \\ Perturbation-based \\Perturbation-based \\Perturbation-based \\Similarity-based \& Surrogate-based \\Similarity-based \& Surrogate-based \\Perturbation-based \\Similarity-based \& Surrogate-based} & \makecell[l]{BA \\ BA \\BA \\BA\\BA\\BA\\BA\\BA} & \makecell[l]{NF, PG, SD \\ NF\\PG\\AN\\-\\NF, PG, SD\\AN\\SD}& \makecell[l]{PA \\ AA \\AA \\AA\\PA\\PA\\AA\\PA}& \makecell[l]{NL\\ NL\\NL\\NL\\NL\\NL\\NL\\NL} & \makecell[l]{NC\\NC\\NC\\NC\\NC\\NC\\NC\\NC} & \makecell[l]{HOMO, GSDD\\ MP\\MP} \\
        \hline
        \makecell[l]{Zhang et al.~\cite{zhang2021graph} \\ Xu et al.~\cite{xu2024attacks} \\ Devil in disguise~\cite{meng2023devil}} & AIA & \makecell[l]{Perturbation-based (node features)\\Perturbation-based (node features)\\Perturbation-based} & \makecell[l]{BA\\WA\\BA} & \makecell[l]{NF\\NF\\AN} & \makecell[l]{AA \\ AA\\AA} & \makecell[l]{GL\\NL\\NL} & \makecell[l]{GC\\NC\\NC} & --- \\
        \hline
        \makecell[l]{Wu et al.~\cite{wang2022group}\\Zhang et al.~\cite{zhang2022inference}} & PIA & \makecell[l]{Surrogate-based\\Surrogate-based} & \makecell[l]{WA(node embeddings), BA\\BA} & \makecell[l]{NF\\GF} & \makecell[l]{PA\\PA}  & \makecell[l]{Group-level\\GL} & \makecell[l]{GC\\GC} &  \\
        \hline
        \makecell[l]{Zhang et al.~\cite{zhang2022inference} \\Devil in disguise~\cite{meng2023devil}} & GRA & \makecell[l]{Surrogate-based \\Perturbation-based} & \makecell[l]{BA\\BA} & \makecell[l]{GF\\AN} & \makecell[l]{PA\\AA} & \makecell[l]{GL\\NL} & \makecell[l]{GC\\NC} & --- \\
        \hline
        \makecell[l]{Wu et al.~\cite{wu2022model}} & MSA & \makecell[l]{Surrogate-based} & \makecell[l]{BA} & \makecell[l]{NF, PG,SD} & \makecell[l]{PA} & \makecell[l]{NL} & \makecell[l]{NC} &  \\
        \hline
    \end{tabular}
    \end{adjustbox}
    \label{tab:methods_summary}
\end{table*}

\subsection{Adversary's Knowledge}
As FL protocol designs contain vulnerabilities for both client-side and server-side, an adversary can be a malicious client and a malicious server, referring \textit{client-side attacks} and \textit{server-side attacks}. \textit{Client-side attacks} can observe the global parameters and control its local datasets, local updates (i.e., local weights and gradients) according to the adversary's knowledge~\cite{ma2023loden,zhang2023agrevader}. \textit{Server-side attacks} can observe individual updates over time, manipulate the training process, and control the view of clients on the global parameters based on the adversary's knowledge (i.e., black-box, gray-box or white-box)~\cite{zhang2022privacy,lyu2020threats,fang2020local}. 
We summarise the knowledge of both sides of adversary to view what it can control and view during the model training phase and inference phase.
\begin{itemize}
    \item \textbf{Black-box setting.} In a black-box setting, the adversary is strictly limited to what information it can control and view. During the training phase, \textit{client-side adversary} can only control its local dataset $D^{(k)} = (G^{(k)},Y^{(k)})$, but it cannot see its local updates $\nabla^{k,l} = (M^{k,l}, U^{k,l}, R^{k,l})$, its local learning algorithm and global parameters $W^{(k)}$~\cite{rong2022fedrecattack,zhang2023agrevader}. \textit{server-side adversary} can control global aggregation rules and global parameters, but it cannot access to clients' datasets. During the inference phase, \textit{client-side adversary} can only observe the prediction output of the global model (e.g., posteriors, confidence scores, labels) through an API, which is public after the training phase. \textit{server-side adversary} can view global model output, the changes of global parameters, and local updates but not specific data.
    \item \textbf{Gray-box setting.} Due to the training phase. \textit{client-side adversary} has access to both its local dataset $D^{(k)} = (G^{(k)},Y^{(k)})$ and local updates $\nabla^{k,l} = (M^{k,l}, U^{k,l}, R^{k,l})$. The global model parameters are hidden from the adversary~\cite{zhang2023agrevader}. \textit{server-side adversary} can control global aggregation rules (in a black-box setting), but neither can access nor view client datasets. The key consideration behind this assumption is that although the adversary may steal information about global model, however, there are growing protecting global model via different methods to mitigate privacy leakage issue of sharing the global model with clients during the training phase. Therefore, to simplify the discussion and explanations, we restrict the adversary's capability to view the global model parameters. During inference phase, \textit{client-side adversary} and \textit{server-side adversary} have the same observation as in the black-box setting, respectively. 
    \item \textbf{White-box setting.} White-box setting disclose more information to either \textit{client-side adversary} or \textit{server-side adversary}. For \textit{client-side adversary}, the adversary has complete control over the its local dataset, local updates, local algorithm, and global model parameters, but it cannot control over the server aggregator~\cite{zhang2023agrevader}. For \textit{server-side adversary}, the adversary can control the global model, local clients' dataset and view uploaded local updates. But in realistic, it is very dangerous to allow adversary to access all local clients' datasets, which break decentralisation privacy-preserving in FL scenarios. Therefore, we restrict the adversary's advantage by assuming that the information about the local datasets is completely excluded from the \textit{server-side adversary}'s view.
\end{itemize}

\subsection{Adversary's Capability}
 We explain and summarise the adversary's capability based on the what the adversary can control and view under its knowledge.
 \begin{itemize}
    \item \textbf{Obtain posteriors.} In black-box setting, the adversary can only obtain nodes’ posteriors by querying the target model and obtain corresponding prediction output. This is supported by many commercial APIs customised for graph learning tasks. Using obtained posteriors has been widely adopted by recent privacy leakage attacks in ML. In this case, the adversary is required to have knowledge of shadow datasets or auxiliary dataset from the same or different domain as the target training dataset. The adversary utilises the auxiliary dataset to train a surrogate model to get attack features to train attack model to steal sensitive information. 
    \item \textbf{Conduct perturbation.} In gray-box and white settings, the \textit{client-side adversary} enables to perform perturbation, such as injecting single or multiple auxiliary nodes into clean graph (e.g., creating new user accounts in social networks (Facebook, Twitter, Weibo), adding new edges to existing nodes in graph (e.g., the created new accounts to follow existing users), perturbing node features (e.g., created new accounts with following different projects and then follow existing users or add noise to node feature vectors). The \textit{server-side adversary} can manipulate aggregated parameters or gradients and global model.
\end{itemize}

\section{Privacy against GNN}
\begin{figure*}[t]
    \centering
    \includegraphics[width=\linewidth]{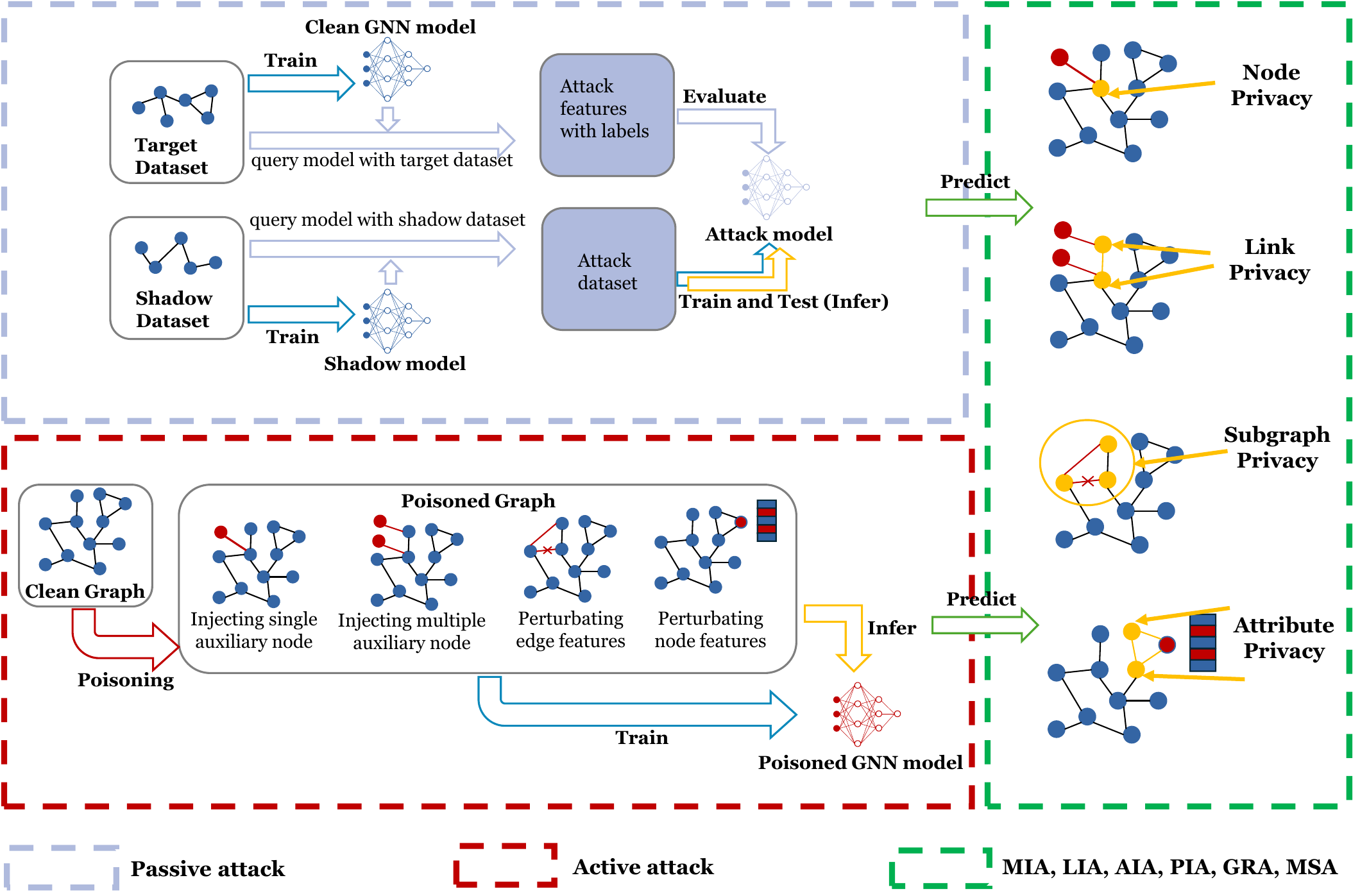} 
    \caption{The illustration of process of different privacy attacks against GNNs. When adversaries only have back-box access to target model and knowledge of shadow dataset, surrogate attacks are the common methodologies to use to generate attack features to train attack model to infer privacy information in GNNs (as shown in the purple dotted box). When adversaries have knowledge of node features, partial graph, or subgraph, there are different poisoned methodologies to poison clean graph by injecting auxiliary nodes, perturbation node features, or manipulating graph structure during either a training or inference process to produce privacy leakage attacks.}
    \label{fig:Privacy-Threat-GNNs}
\end{figure*}
Previous studies in machine learning have provided various techniques to steal sensitive information using surrogate-based attacks~\cite{shokri2017membership, salem2018ml,truex2019demystifying, carlini2022membership} or perturbation-based attacks (i.e., data poisoning attacks and model poisoning attacks)~\cite{tang2022mitigating, tramer2022truth,chen2022amplifying, mahloujifar2022property, wang2022poisoning, chaudhari2023snap}. 
The general idea on surrogate-based attacks is to train surrogate models to imitate the behaviours of the target model to obtain the ground truth about attack samples (e.g., the ground true about membership in attack samples~\cite{shokri2017membership, salem2018ml, truex2019demystifying, carlini2022membership}, the group true about property in attack samples~\cite{zhou2021property}), and then train the attack model on the labelled inputs and outs of the surrogate models. Perturbation-based attacks aim injecting poisoned samples into training data to make and amplify the model more sensitive to the decision boundaries of specific samples (e.g., membership inference attacks or property inference attacks~\cite{melis2019exploiting}) to amplify specific data distribution. Moreover, model poisoning attacks focus on tampering with model updates, making model more likely to leak specific data privacy~\cite{fang2020local}. 

Motivated by privacy inference techniques, researchers have recently explored privacy inference on GNNs. However, since GNNs learn graphs and a graph consists of nodes and edges with node features or edge features, and the nodes are connected via edges, which pose more potential objects to attack than non-graph data~\cite{zhu2024graphtheft}. For example, social networks are often represented as graphs, where nodes are user accounts and edges are social relationships between users. Although such information often requires access to control, adversaries can use various techniques to steal sensitive information, such as revealing the relationships between users by measuring the similarity of the model output on targeted users via API~\cite{he2021stealing}. 

An adversary may target private information at graph-level or node/link-level surfaces. The graph-level information contains the global information of the graph (e.g., the number of nodes/links, the member of specific nodes/links in the graph, the graph density). Node/link-level refers to information of individual nodes or links (e.g., node features, links between nodes). These information disclose potential privacy threats in GNNs, such as membership inference attacks~\cite{wu2021adapting}, link inference attacks~\cite{wu2022linkteller}, property inference attack~\cite{wang2022group}, graph reconstruction attacks~\cite{zhang2022inference}. Existing privacy inference attacks in GNNs can be summarised into two three classes.
\begin{itemize}
    \item \textbf{Similarity-based attacks.} Similarity-based attacks exploit measuring similarity of feature distribution, graph structures and model outputs to thief private information. The intuition behind similarity-based attacks is that if nodes with similar distributed node features, distributed graph structures, or model outputs, they are likely to connected (e.g., LIA~\cite{he2021stealing}), or have same attributes (e.g., AIA~\cite{zhang2021graph}), or participating in model training process (e.g., MIA~\cite{conti2022label}).
    \item \textbf{Surrogate-based attacks.} Surrogate-based attacks in GNNs follow the same idea from privacy against ML. An adversary trains a surrogate GNN model to mimic the behaviours of the target model to infer private information about graphs. The adversary first either obtains a partial original graph or shadow data with a similar structure and node/edge distribution to construct shadow graph. Then, it trains the surrogate model to approximate the target model's decision-making process. The adversary collects inputs (e.g., node embeddings, posteriors) and corresponding outputs from the surrogate model to generate the attack dataset to train an attack model (e.g., a binary classifier) to steal private information (e.g., MIA(\cite{wu2021adapting,he2021node,olatunji2021membership}), PIA~\cite{wang2022group}, LIA(\cite{he2021stealing,wu2024link,zhang2023demystifying})).
    \item \textbf{Perturbation-based attacks.} Perturbation-based attacks include data poisoning attacks (e.g., injecting auxiliary nodes~\cite{mai2023vertical, song2023gnnbleed, meng2023devil}, perturbing edges and node features~\cite{wu2022linkteller}) and model poisoning attacks to manipulate model updates to bias learning towards privacy leakage on specific samples (occur in FL settings).
\end{itemize}
Notably, similarity-based attacks and surrogate-based attacks are passive attacks, as they exploit inherent model properties without directly modifying the training process. In contrast, perturbation-based attacks are active attacks, as they involve direct interference with data or model updates to enhance privacy leakage. Fig.~\ref{fig:Privacy-Threat-GNNs} summarises existing privacy threat models and different level privacy leakage issues on GNNs. 

\section{How to evolve privacy leakage to FedGNNs}
FedGNNs are proposed to mitigate the problem of collaborative learning of distributed graph data in protecting privacy since graph data are often held by different data owners(\cite{he2021spreadgnn, he2022spreadgnn}). Although each data owner can collaborative to train a global model without sharing raw data to alleviate the privacy risk of sharing raw data, FedGNNs also introduce new privacy challenges due to the cross-client graph-structured data dependency and message-passing mechanism in FedGNN scenarios. 

In this section, we discuss how privacy issues on GNNs evolve to FedGNNs to further amplify graph data privacy. Do they primarily stem from cross-client nodes, cross-client edges, cross-client message passing, distributed graph structures, in different FL adversarial settings, or a combination of all of them characteristics? As graphs can be homogeneous graphs or heterogeneous graphs, we discuss the privacy issues on homogeneous FedGNNs which handle homogeneous graphs, and heterogeneous FedGNNs which learn heterogeneous graphs in terms of graph structured data dependency and message passing characteristics under different attack modes. 

\subsection{How Graph-structured Data Dependency and Message Passing Mechanisms Evolve in FedGNNs}
\subsubsection{Graph-structured data dependency}
Graph structured data dependency is the inherent association between nodes in graphs, which is represented by edges in graphs. Hence, in GNNs, node embeddings aggregate the feature information from its feature and its neighbours~\cite{wu2020comprehensive}. 
In FedGNNs, graph data is typically partitioned across clients, including horizontal partitioning~\cite{zhang2023multi} and vertical partitioning(\cite{chen2020vertically,mai2023vertical}). The partition leads to the connected nodes being distributed across different clients, resulting in cross-client dependency problems~\cite{meng2021cross}. 

\begin{figure}[h]
    \centering
    \includegraphics[width=\linewidth]{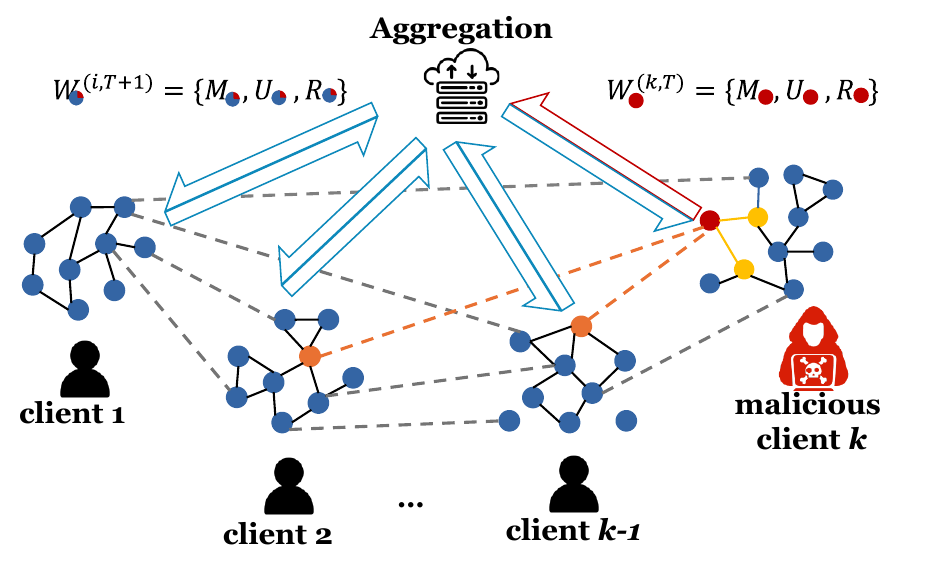} 
    \caption{The illustration of privacy leakage via graph-structured data dependency in FedGNNs with cross-edge between nodes between clients.}
    \label{fig:graph-structured dependancy-with cross edge}
\end{figure}

\begin{figure}[h]
    \centering
    \includegraphics[width=\linewidth]{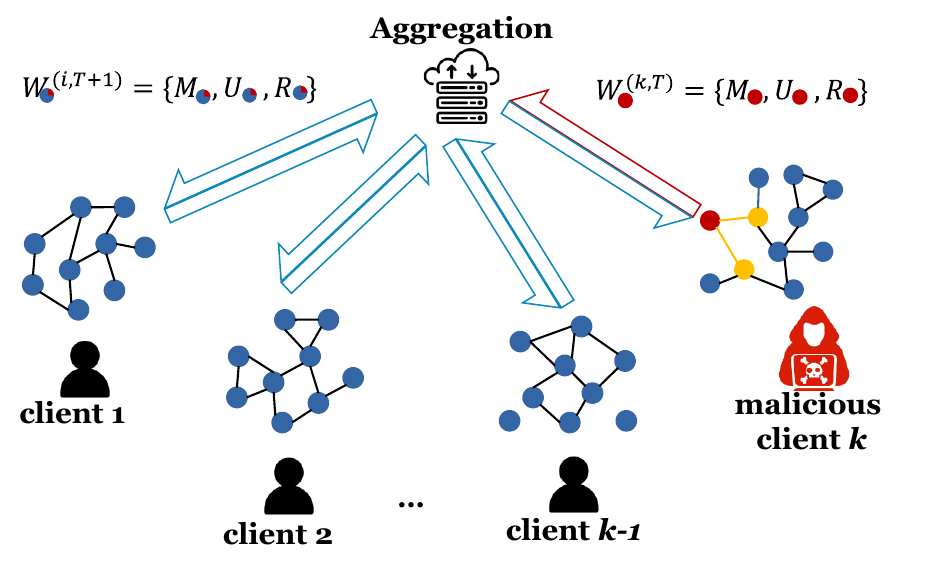} 
    \caption{The illustration of privacy leakage via graph-structured data dependency in FedGNNs without cross-edge between nodes between clients.}
    \label{fig:graph-structured dependancy-without cross edge}
\end{figure}

As illustrated in Fig.~\ref{fig:graph-structured dependancy-with cross edge} and Fig.~\ref{fig:graph-structured dependancy-without cross edge}, the graph-structured data dependency can be divided into two scenarios in FedGNNs: 1) global distributed graph-structure data dependency with local intra-graph structure and cross-client inter-graph structure data dependency (i.e., cross-client nodes, cross-client edges) and 2) local distributed graph-structure data dependency with local intra-graph structure data  dependency~\cite{zhang2021federated}

For example, as illustrated in Fig.~\ref{fig:graph-structured dependancy-with cross edge}, a client-side adversary (e.g., malicious client $k$) may exploit cross-client structural dependencies to infer the existence of cross-client edges. By introducing perturbations into its local graph, such as poisoning victim nodes, injecting auxiliary nodes, or manipulating node or edge features, the adversary can influence the representations of structurally connected nodes. These perturbations propagate through message transformation and aggregation over local intra-graph structures (i.e., solid lines) and, where supported by cross-client message passing, inter-graph structures (i.e., dotted lines).
\begin{figure*}[t]
    \centering
    \includegraphics[width=\linewidth]{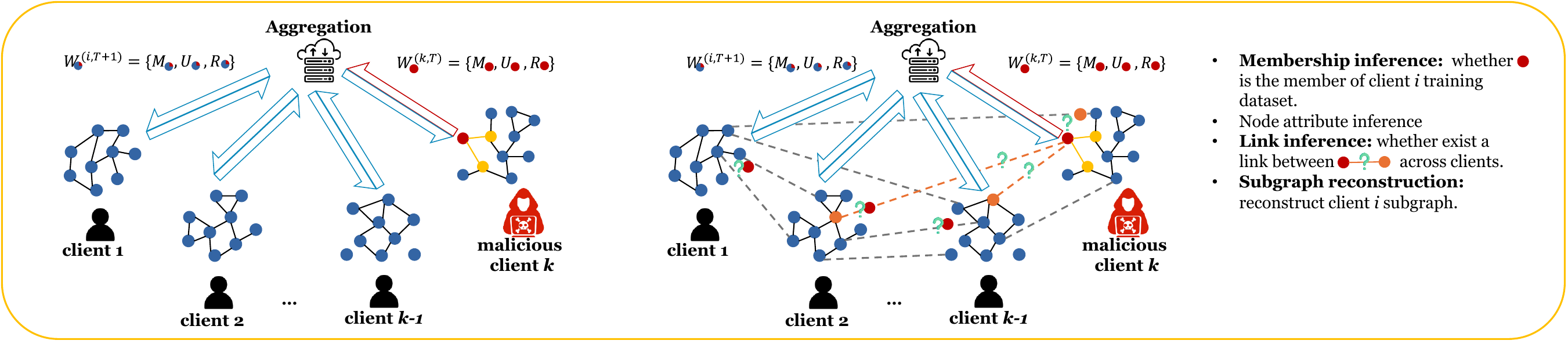} 
    \caption{The illustration of cross-client privacy leakage induced by graph-structured data dependencies in FedGNNs with and without explicit cross-client edges, illustrating how federated model aggregation may facilitate membership inference, node attribute inference, link inference, and subgraph reconstruction.}
    \label{fig:fedgnn-privacy-induced-by-gnn-by-graph-structure-data-dependancy}
\end{figure*}
Besides the direct propagation through graph connectivity,the effects of such perturbations can be encoded in local model updates (e.g., model parameters or gradients), which are subsequently uploaded to the server, incorporated into the global model through aggregation, and redistributed to participating clients. Therefore, federated model interactions establish an additional, indirect pathway for information propagation, even in the absence of explicit cross-client edges, as illustrated in Fig.~\ref{fig:graph-structured dependancy-without cross edge}.

Fig.~\ref{fig:fedgnn-privacy-induced-by-gnn-by-graph-structure-data-dependancy} illustrates these two scenarios from a privacy perspective, illustrating how graph-structured data dependencies can give rise to cross-client privacy leakage through federated model interactions. By exploiting the structural information encoded in shared model updates and the resulting model behaviours, adversaries may infer 
sensitive information about other clients' private graphs, including node membership, node attributes, cross-client connectivity, and subgraph structures.

Hence, the privacy leakage in FedGNNs is not confined to explicit graph connectivity. Rather, the interplay between graph-structured data dependencies and federated model aggregation induces the privacy exposure beyond individual client boundaries, resulting both direct and indirect information leakage pathways that distinguish FedGNNs from conventional GNNs and FL.

\subsubsection{Message-passing mechanism}
\begin{figure*}[h]
    \centering
    \includegraphics[width=\linewidth]{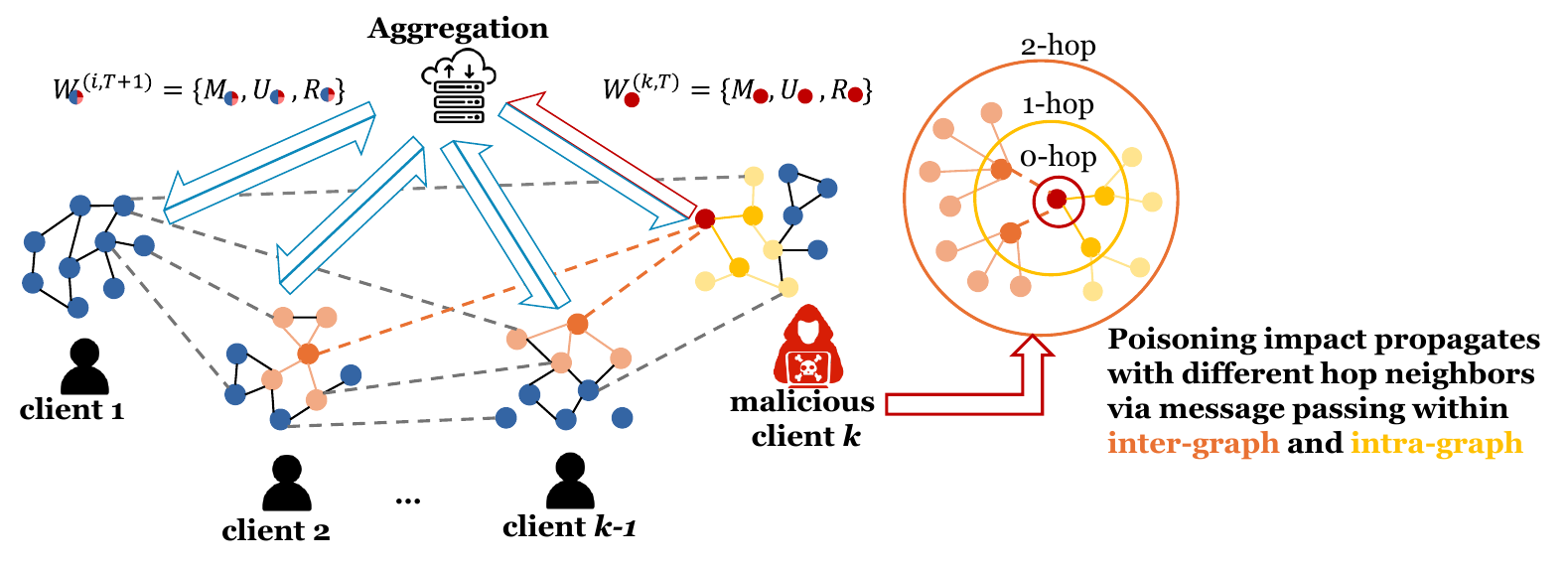} 
    \caption{The illustration of privacy leakage via message passing in FedGNNs with cross-edge between nodes between clients.}
    \label{fig:messag passing-with cross edge}
\end{figure*}
Message passing is the core operation process of graph neural networks~\cite{zhao2023unveiling}, which updates the central node representation by iteratively aggregating and transforming information from neighbouring nodes. In FedGNNs, the message passing mechanism lies in the introduced channels that information flows through distributed graph structure with inter-graph cross-client and intra-graph structures, and expansion of message propagation to other clients, including cross-client message passing and within-client message passing. 

\begin{figure*}[h]
    \centering
    \includegraphics[width=\linewidth]{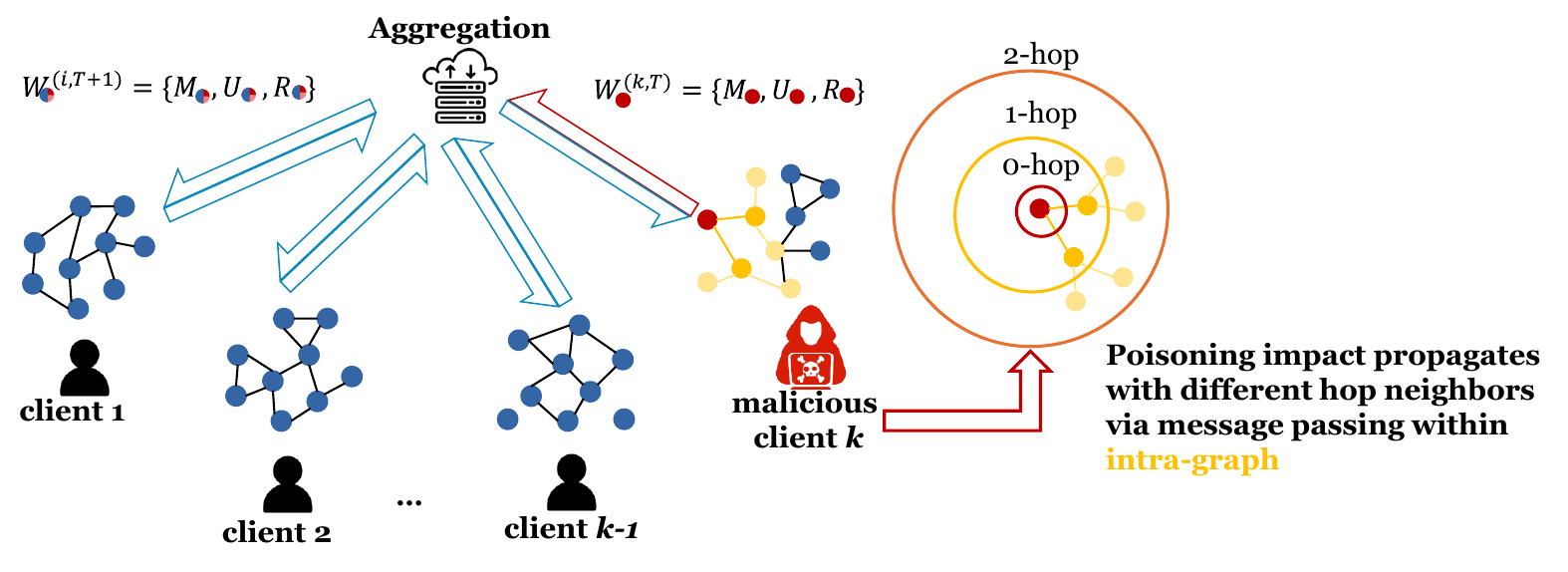} 
    \caption{The illustration of privacy leakage via message passing in FedGNNs without cross-edge between nodes between clients.}
    \label{fig:messag passing-without cross edge}
\end{figure*}

In traditional GNNs, the message passing process is controlled by a single data holder. In FedGNN, shown as in Fig.~\ref{fig:messag passing-with cross edge} and Fig.~\ref{fig:messag passing-without cross edge}, messages implicitly pass across clients via inter-graph and intra-graph structures, which make it more difficult for privacy protection. For instance, due to inter-graph cross-client graph structures and intra-graph structures, when messages are passed between client $k$ and client $k-1$, client $k-1$ local training will receive auxiliary support from the message passed from client $k$ nodes. 

Similarly, client $k$ local training receives auxiliary support from the message passed from client $k-1$ node. That is, whether it is inter-graph cross-client message passing or intra-graph message passing, the message passing process is an interactive process. Therefore, even if intra-graph message passing privacy protection measures are implemented, it is difficult to eliminate cross-client information leakage.

Moreover, in traditional GNNs, the range of message propagation and transformation is limited to an individual graph data owner. In FedGNNs, through intra-graph edges in local $L$-layer GNNs and inter-graph cross-client structures, messages can be propagated to more platforms~\cite{tan2023federated}, such as messages from nodes in client $k$ are propagated to their $L$-hop neighbours who are in other clients via inter-graph edges. 

Fig.~\ref{fig:messag passing-without cross edge} shows a scenario without cross-client edges. In this case, message passing is limited to intra-graph, seemingly more secure. However, the message passing mechanism may still lead to privacy leakage. The malicious client $k$ can obtain structural and feature information from within other clients by analysing global model parameters in a white-box setting, particularly parameter changes related to multi-hop neighbours. Especially, when the number of model layers increases, causing node representations to contain information from neighbours at far away distances.

\subsection{Privacy Attacks on FedGNNs}
Privacy attacks are popular and well-developed topic in various domains such as recommendation systems~\cite{han2024subgraph}, healthcare systems~\cite{zheng2022multi}. A branch of privacy research is to develop privacy attack models, which has received much attention during recent years. However, attacks models with respect to FedGNNs has only been explored very recently since FedGNNs techniques are relatively new relatively new compared with GNNs in a centralised way, and the irregular graph structural data dependency and message passing exhibit in FL scenarios poses unique challenges in homogeneous FedGNNs and heterogeneous FedGNNs.  

In this section, we summarise papers that have develop privacy issues and attack models specifically targeting FedGNNs. We classify the privacy issues and privacy attack models induced from GNNs on FedGNNs into four categories: 1) privacy-induced by graph structural data dependency on homogeneous FedGNNs (PGSHo), 2) privacy-induced by message passing mechanism on homogeneous FedGNNs (PMPHo), 3) privacy-induced by graph structural data dependency on heterogeneous FedGNNs (PGSHe), and 4) privacy-induced by message passing mechanism on heterogeneous FedGNNs (PMPHe). 

In PGSHo, the FedGNN models are often learn the homogeneous graphs and adversaries often infer or extract privacy issues (e.g., relationships, graph structures) induced by graph structural data dependency characteristics. In PMPHo, adversaries exploit the message passing mechanism in homogeneous FedGNNs to extract sensitive information (e.g., node features/attributes, relationships). The propagation and transforms of message from neighbours allows adversaries to infer information about nodes beyond their immediate neighbourhood, creating expanded attack surfaces across client boundaries. 

In PGSHe, adversaries leverage the complex relationships between different types of nodes in heterogeneous graphs to infer sensitive structural information. The diverse node and edge types in heterogeneous FedGNNs create unique structural fingerprints that can be exploited to identify entities and their relationships across distributed environments. In PMPHe, adversaries target the sophisticated meta-path based message passing mechanisms in heterogeneous FedGNNs. By analysing how information flows along specific semantic paths between different node types, adversaries can extract sensitive domain knowledge and cross-type relationships, particularly problematic in domains like healthcare where meta-paths may reveal patient-disease-treatment patterns. 

All the privacy issues, different types of adversaries in FedGNNs can leverage similarity-based attacks, susurrate-based attacks, perturbation-based attacks to steal sensitive information or break property intelligent of target model FedGNNs under their knowledge and capabilities.

\begin{table*}[h]
\centering
\caption{Categorise of Privacy issues, Methods and the explanation Characteristics. \\ NOTE: \textbf{Tpye: } client-side attacks (client), server-side attacks (server);\textbf{Defence:} Local node-DP (node-LDP), random response (RR); \textbf{Knowledge: } Black-box (BA), Gray-box (GB), White-box (WB); \textbf{Assumption: } Node features (NF), Graph features (GF), Partial graph (PG), Shadow dataset (SD), Auxiliary nodes (AN); \textbf{Mode:} active attack (AA), passive attack (PA); \textbf{Level:} Node-level (NL), Edge-level (EL), Graph-level (GL); \textbf{Task:} Node classification (NC), Graph classification (GC); \textbf{Phase:} training phase (TP), inferring phase (IP)}
\renewcommand{\arraystretch}{1.3}
\begin{adjustbox}{max width=\textwidth}
\begin{tabular}{lllccccccc}
\hline
\multirow{2}{*}{Privacy Issue} & \multirow{2}{*}{Category} & \multirow{2}{*}{Methodology} & \multirow{2}{*}{Defence} & \multicolumn{6}{c}{Adversaries} \\ 
\cline{5-10}  
& & & & Type & Knowledge & Assumption & Level & Task & Goal \\ 
\hline
 & PGSHo  &     &      &           &            &       &            \\ \hline
 \makecell[l]{Graph-Fraudster~\cite{chen2022graph}} & PMPHo                              &   &  &  Client         &            &       &           \\ \hline
\makecell[l]{User-item privacy~\cite{wu2021fedgnn}\\Semantic privacy~\cite{yan2024federated}} & PGSHe & \makecell[l]{-\\ Surrogate-based }   & \makecell[l]{Node-LDP\\RR,Node-LDP}  &  \makecell[l]{Client\\Client}  &            & - & -  \\ \hline
\makecell[l]{Graph-Fraudster~\cite{chen2022graph}} & PMPHe & \makecell[l]{Surrogate-based} & \makecell[l]{-} & \makecell[c]{Client} & \makecell[c]{-} & \makecell[c]{-} & \makecell[c]{NL} & \makecell[c]{NC} & \makecell[c]{LIA} \\ \hline
\end{tabular}
\end{adjustbox}
\label{tab:categorise-privacy-issues-on-FedGNNs}
\end{table*}

\subsubsection{Privacy-induced by graph structural data dependency on homogeneous FedGNNs (PGSHo)}

Homogeneity is a core property of graph data, which means that connected nodes tend to have similar features and labels~\cite{xue2022quantifying}. Homogeneity presents two aspects in GNNs, which are proximity homogeneity and structure homogeneity~\cite{tan2023federated,yuan2024unveiling}. These homogeneity enable GNNs to effectively learn node representations and improve prediction performance. However, in FedGNNs, the homogeneity includes three aspects which are proximity homogeneity, structure homogeneity and cross-client edge proximity homogeneity. 

\begin{figure*}[h]
    \centering
    \includegraphics[width=\linewidth]{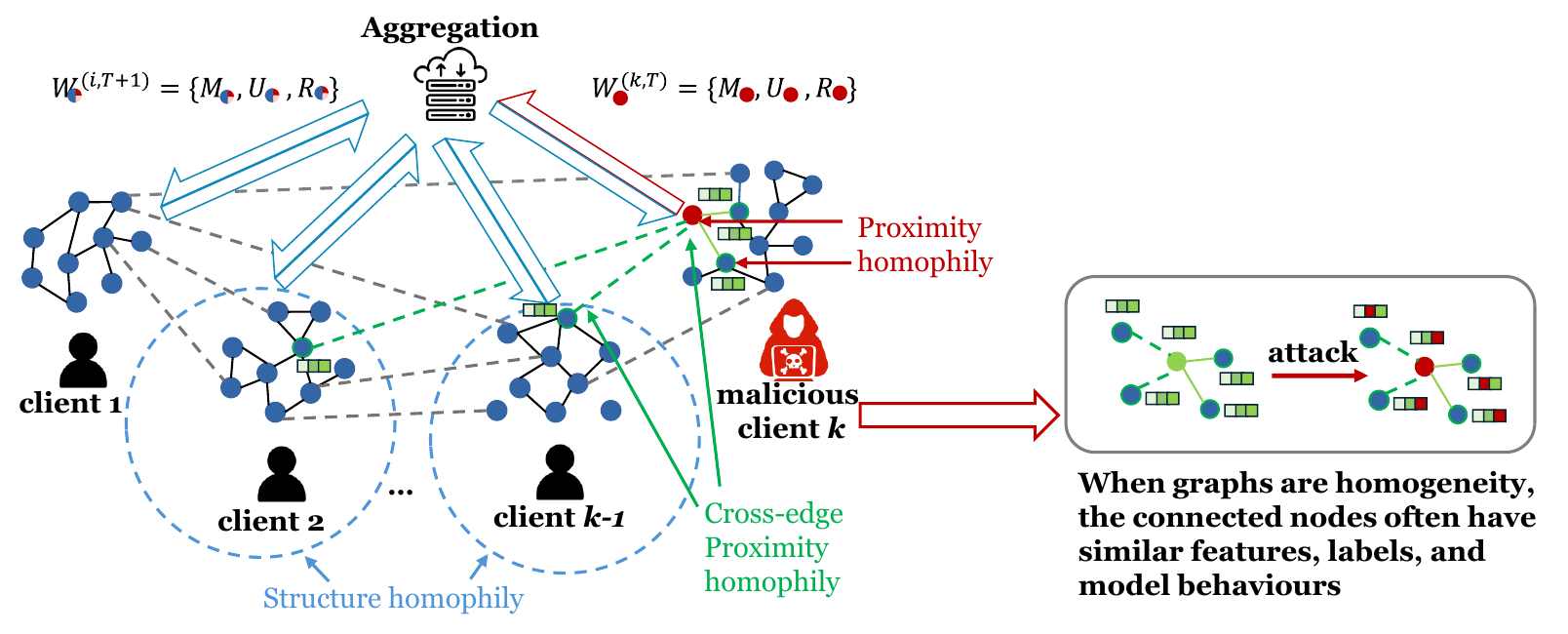} 
    \caption{Illustration of privacy leakage via homogeneity in FedGNNs with cross-edge between nodes between clients.}
    \label{fig:homo-with cross edge}
\end{figure*}

\begin{figure*}[h]
    \centering
    \includegraphics[width=\linewidth]{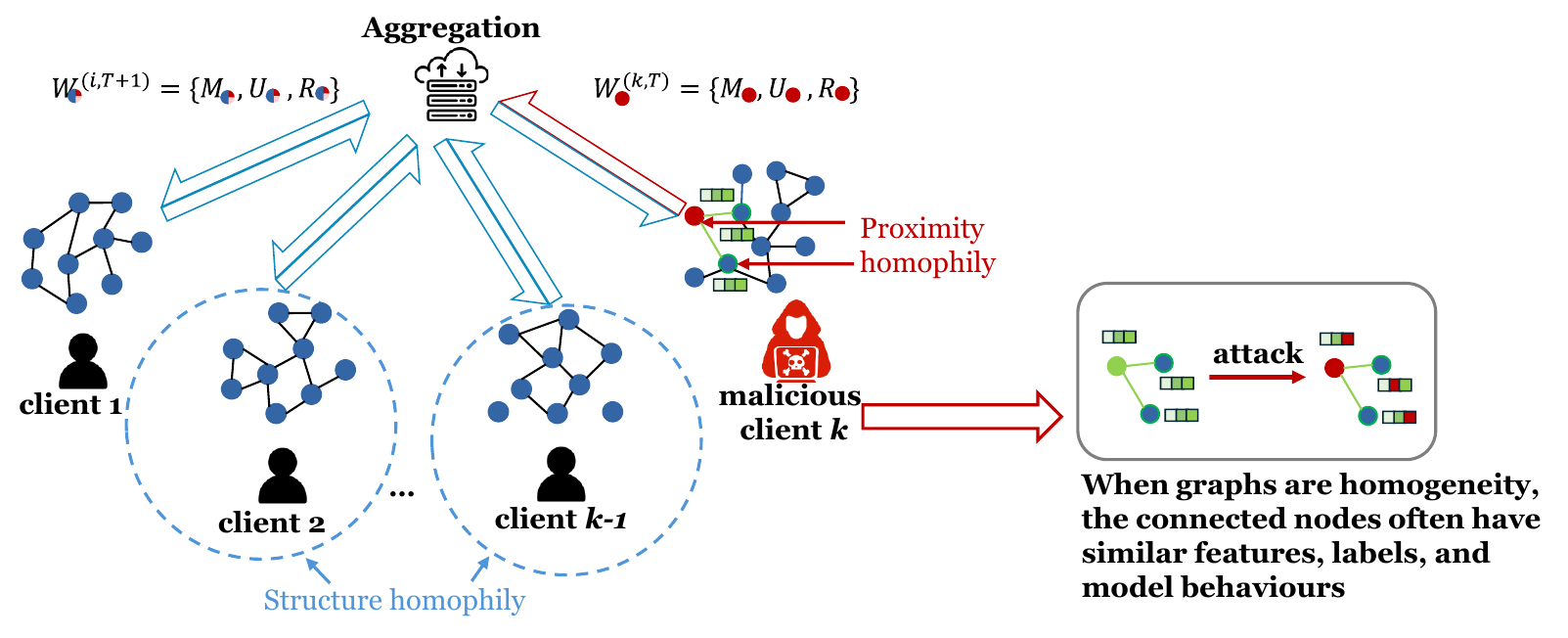} 
    \caption{Illustration of privacy leakage via homogeneity in FedGNNs without cross-edge between nodes between clients.}
    \label{fig:homo-no cross edge}
\end{figure*}

Fig.~\ref{fig:homo-with cross edge} and Fig.~\ref{fig:homo-no cross edge} present two scenarios of the risks of homogeneity privacy leakage in FedGNN with and without cross-client edges. The structure homophily indicates subgraphs from different clients have similar structural features or the special node in different clients has similar neighbours relationships. Proximity homogeneity, and cross-edge proximity homogeneity highlight the feature similarity between linked nodes in intra-graph and inter-graph, which homogeneous nodes are likely linked as they have similar node features, labels, and model output behaviours. The multi-dimensional homophily provides adversaries more useful information as the adversaries can steal private information from other clients by inferring similarity feature distributions and graph structural distributions. 

Privacy issues induced by graph structural data dependency on homogeneous FedGNNs occur in models based on intra-graph structure and cross-client inter-graph structure. Recently, a trend of increasing popularity in researching PGSHo on FedGNNs have been observed. 

\textbf{Passive attacks:} Under passive attacks, typically with limited information about the FedGNN model (e.g., in a black-box setting), both adversaries from client-side and server-side can exploit susurrate-based attacks to adopt a model similar to the target FedGNN model. Subsequently, the adopted model is tuned so that it has a similar performance as the target model in terms of criteria such as posteriors, confidence score and decision boundary. 

In addition, due to homogeneous characteristics, the linked nodes in graphs tend to have similar features and labels~\cite{xue2022quantifying}, client-side and server-side adversaries can leverage another passive attack, similarity-based attacks to infer whether there exist links (i.e., LIAs), specific attribute (i.e., AIAs), specific property (i.e., PIAs) in nodes, or similar subgraph structures (i.e., GSAs) in subgraphs by measuring the similarity distance with respect to nodes features (e.g., in a white-box setting, that adversaries has access to node features), labels or posteriors (e.g., in black-box and white-box setting, that adversaries can query API of the target FedGNN model to obtain predicted labels or posteriors, confidence score).

\textbf{Active attacks:} In active attack scenarios, adversaries deliberately exploit graph structural data dependency to extract sensitive information. Client-side adversaries can insert specially crafted perturbations into their local graph structures, then observe how these structural modifications propagate through the model via the target model outputs in a black-box setting or global updates in a white-box setting. The propagation reveal information about the broader graph structure due to the homogeneity-induced consistent behaviour across similar structures.

For server-side adversaries can manipulate the aggregation process to amplify structural privacy. By strategically weighting client contributions during aggregation, malicious servers can enhance the visibility of structural by analysing gradients.

\subsubsection{Privacy-induced by message passing mechanism on homogeneous FedGNNs (PMPHo)} 
Privacy issues induced by message passing mechanism on homogeneous FedGNNs arise from how information flows between connected nodes through neighbourhood aggregation. In FedGNNs, this message passing creates unique vulnerabilities as the propagation extends across client, leading to information leakage beyond local graph structures. 

\textbf{Passive attacks:} Client-side adversaries in black-box settings can observe how messages propagate from their local nodes to infer attributes of nodes in other clients' graphs. In white-box settings, client-side adversaries gain additional advantage by analysing the message aggregation functions and intermediate node representations. Through careful examination of how features transform across layers, attackers can reverse-engineer the features of nodes multiple hops away, effectively extending their knowledge beyond their immediate neighbourhood. This multi-hop inference capability is particularly concerning in federated settings where the natural boundary between clients should theoretically limit information exposure.

Server-side adversaries, even in black-box settings, can analyse the pattern of model updates to infer how messages have propagated across the entire federated graph. By tracking the evolution of node representations across training rounds, malicious servers can reconstruct significant portions of the message passing pathways, revealing sensitive connectivity patterns and node features distributed across multiple clients.

\textbf{Active attacks:} Client-side adversaries can inject specially crafted feature perturbations that propagate through the message passing mechanism. By tracking how these "tracer" perturbations influence distant nodes in subsequent model updates, adversaries can map information flow pathways and infer both connectivity and node attributes across clients.

\subsubsection{Privacy-induced by graph structural data dependency on metapath-heterogeneous FedGNNs (PGSHe)}
\begin{figure}[h]
    \centering
    \includegraphics[width=\linewidth]{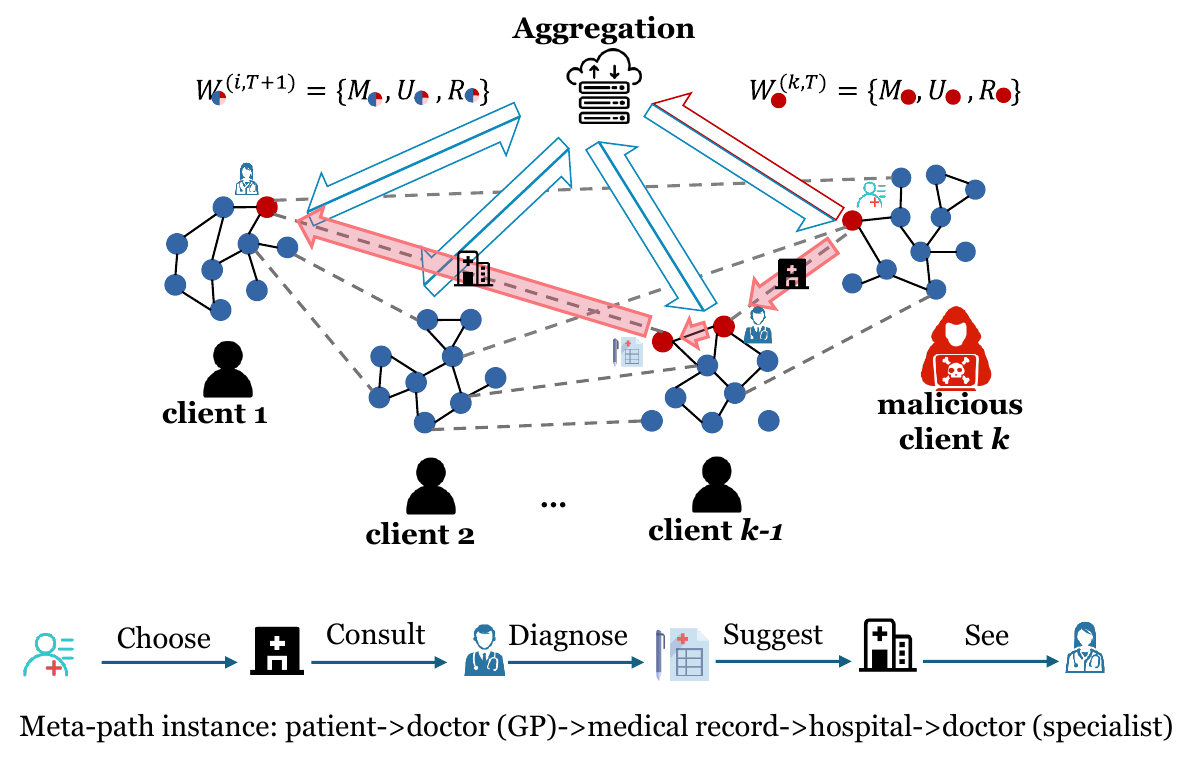} 
    \caption{Illustration of privacy leakage via metapath data dependency in FedGNNs with cross-edge between nodes between clients.}
    \label{fig:metapath-with cross edge}
\end{figure}

Unlike homogeneous GNNs, metapath-guided heterogeneous GNNs are powerful tools for processing multi-type nodes and edges, and can capture complex semantic relationships~\cite{zhang2019heterogeneous,yang2023simple}. A metapath is a series of edges connecting two nodes that follows a specific node type pattern, which presents as $\mathcal{P} = A_1 \xrightarrow{R_1} A_2 \xrightarrow{R_2} ... \xrightarrow{R_l} A_{l+1}$, where $A_i$ is node type, such as patient, doctors, hospital in Fig~\ref{fig:metapath-with cross edge}, $R_i$ indicates the relationship type, such as the patient chooses hospital to consult a doctor, the doctor diagnose and conduct medical record to patient to see the specialist in Fig.~\ref{fig:metapath-with cross edge}. 

In Fig.~\ref{fig:metapath-with cross edge} illustrates the privacy leakage risks of a joint healthcare system based on meta-path heterogeneous graphs in federated environments. The metapath instance $Patient \rightarrow hospital \rightarrow doctor \rightarrow diagnose \rightarrow hospital \rightarrow specilist$ not only aggregate multiple node types (patients, doctors, records, hospitals), but also encompasses the complete medical diagnostic process ($selection \rightarrow consultation \rightarrow diagnosis \rightarrow suggestion \rightarrow review$). In a FL environments, the meta-path may be distributed across multiple clients as patients can be patients of different medical institutions. 

Privacy issues induced by graph structural data dependency on heterogeneous FedGNNs present unique challenges due to the diverse node and edge types involved. Unlike homogeneous graphs, heterogeneous graphs contain rich semantic information encoded in their multiple node types and relation categories, creating sophisticated privacy vulnerabilities when distributed across clients in FedGNNs.

\textbf{Passive attacks:} Client-side adversaries under black-box settings can employ surrogate-based techniques that mimic the target model's behaviour across different node types. By analysing the model's performance on various entity types, attackers can infer cross-type structural relationships that may span multiple clients. The structural heterogeneity creates unique privacy challenges because the connections between different node types often encode semantically meaningful relationships.

\textbf{Active attacks:} Client-side adversaries can carefully design and inject perturbations to specific node types, then observe how these perturbations influence other node types in subsequent model updates. This cross-type influence analysis reveals richer information than in homogeneous settings, as it exposes the semantic relationships between different entity categories.

In a white-box setting, a client-side adversary can manipulate attributes of certain node types in their local graph, then analyse how these changes propagate to other node types through the structural dependencies preserved in the model. These propagation patterns can reveal sensitive cross-type relationships that would otherwise remain private within other clients' data.

\subsubsection{Privacy-induced by message passing mechanism on metapath-heterogeneous FedGNNs (PMPHe)}
Privacy issues induced by message passing mechanisms on heterogeneous FedGNNs represent particularly sophisticated vulnerabilities in FedGNNs. These challenges stem from the complex meta-path based message propagation across different node types, creating semantically rich channels that adversaries can exploit to extract sensitive domain knowledge across client boundaries.

\textbf{Passive attacks:} Under black-box settings, client-side adversaries can observe how embeddings of their local nodes evolve during training, inferring which meta-paths significantly influence the model. Since meta-paths encode domain-specific semantic relationships (e.g., patient$\rightarrow$doctor$\rightarrow$hospital$\rightarrow$treatment), this knowledge can reveal sensitive operational patterns across the federated system. 

White-box client-side adversaries gain substantial advantage by directly analysing meta-path attention weights and transformation matrices. By examining how different meta-paths are weighted and how messages transform when travelling between different node types, adversaries can reverse-engineer detailed semantic relationships that may constitute proprietary domain knowledge distributed across multiple clients.

For server-side attacks, adversaries how updates from different clients contribute to meta-path specific components of the model, malicious servers can reconstruct semantic information flows that reveal multi-step relationships spanning organisations.

\textbf{Active attacks:} In a white-box setting, a client-side adversary might introduce carefully designed feature modifications to certain node types, then analyse how these modifications propagate along specific meta-paths to affect other node types in the global model. 

The analysis of privacy attacks on homogeneous and heterogeneous FedGNNs reveals that privacy leakage arises not only from the information exchanged during federated learning but also from the intrinsic structural and semantic dependencies of graph data and the message-passing mechanisms of GNNs. Although homogeneous and heterogeneous graphs exhibit distinct privacy leakage characteristics, their attack mechanisms share common principles. 

\begin{figure*}[!tp]
    \centering
    \includegraphics[
        width=\textwidth,
        height=0.78\textheight,
        keepaspectratio
    ]{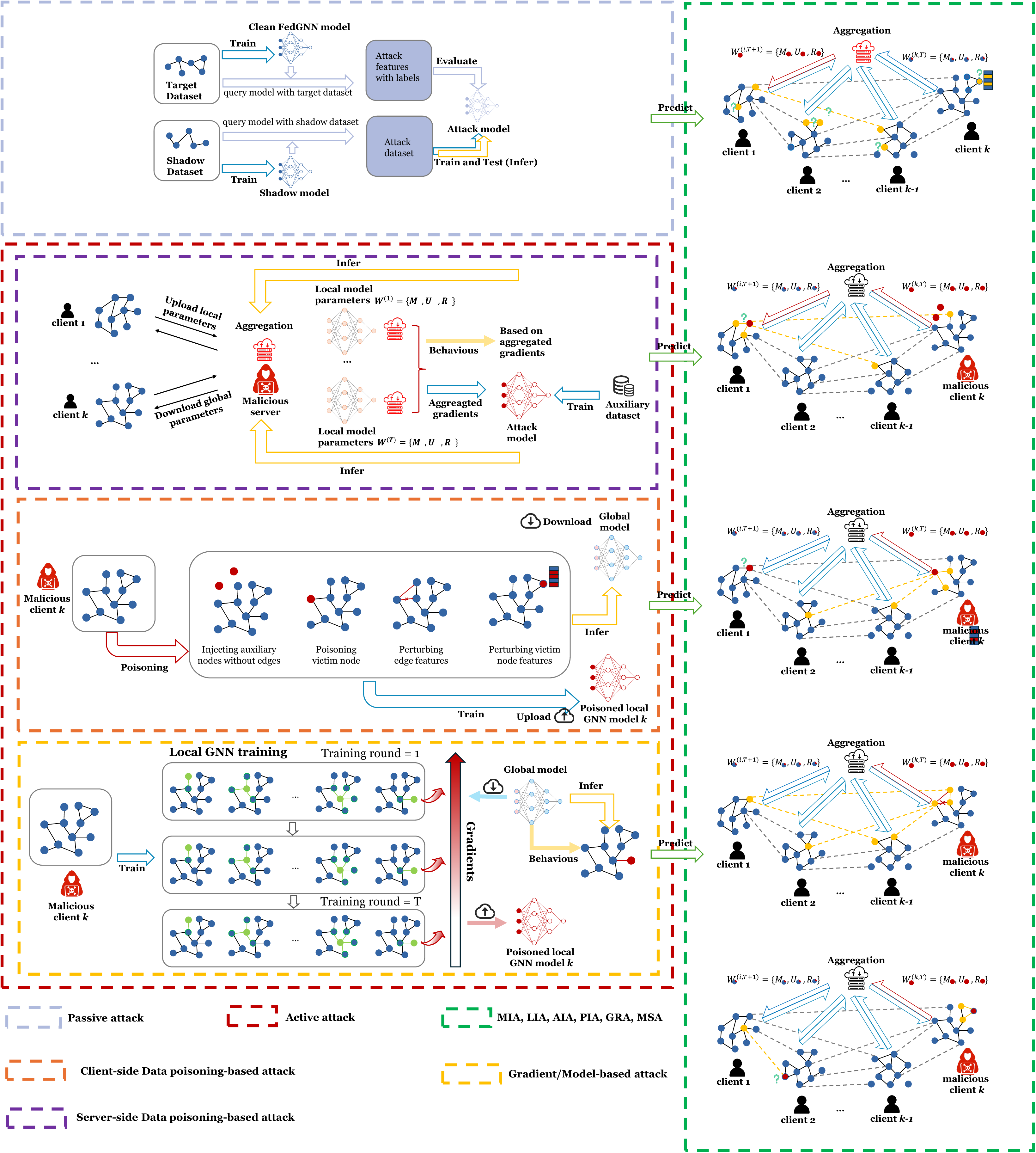} 
    \caption{An overview of privacy attack mechanisms in FedGNNs, distinguishing passive and active attacks according to adversarial capabilities and attack strategies. Passive attacks exploit observable model responses and auxiliary graph data to construct surrogate models and extract privacy-sensitive information without interfering with the federated learning process. Active attacks involve malicious servers or clients that manipulate graph data, local model training, or exchanged model updates to induce or amplify privacy leakage. Specifically, client-side data poisoning exploits node injection, node feature perturbation, and edge manipulation, whereas gradient-and model-based attacks exploit the information encoded in shared model parameters, gradients, and model behaviours across federated training rounds. These attack mechanisms provide different avenues for inferring sensitive node-level and graph-level information, depending on the adversary's knowledge, access privileges, and attack objectives.}
    \label{fig:Privacy-Threat-FedGNNs}
\end{figure*}

As illustrated in Fig.~\ref{fig:Privacy-Threat-FedGNNs}, adversaries can exploit these vulnerabilities either passively, by analysing observable model behaviours and shared information, or actively, by manipulating graph data, local training processes, or model updates to induce or amplify privacy leakage. The combination of the unique characteristics of graph-specific dependencies and federated learning mechanisms introduces privacy risks that extend beyond those encountered in conventional federated learning, highlighting the importance for privacy-preserving techniques that address the interactions between graph structural dependencies, GNN learning mechanisms, and federated models.

\section{Privacy-preserving techniques on FedGNNs}
Researchers have proposed a variety of defense strategies in ML. In this section, we review existing defense methods, focusing on collaborative defense in two dimensions of GNNs and FL. We also discuss future research trends.

\subsection{Differential Privacy}
Differential Privacy (DP) is a privacy protection mechanism with strict mathematical guarantees~\cite{dwork2006differential}, which releases data statistics or the trained model while concealing the information about individuals present in the dataset. Recent advances in GNNs have led to the wide development of DP-GNN to protect graph data, and DP-FL to protect model updates.

\textbf{Differential privacy in GNNs:} In GNN, To defend against privacy inference attacks targeting graph data, one common and simple method is to directly differential privacy mechanism to perturb the training data based on protection goals. It can be summarised as:
\begin{itemize}
    \item \textbf{Node-DP:} To protect the existence of nodes and their connections, Sala et al.~\cite{sala2011sharing} propose a node-DP method for graph generation by conducting an exponential mechanism on degree distributions to maintain structural characteristics. Wang et al.~\cite{wang2013location} develop a node-based perturbation mechanism that adds or removes nodes along with their connections, providing strong privacy guarantees with adjustable utility trade-offs. Daigavane et al.~\cite{daigavane2021node} introduce node-level DP for GNNs by designing a node sampling mechanism with calibrated noise addition, achieving $\epsilon$-DP guarantees while preserving important graph properties. Research~\cite{xiang2024preserving,zhang2024dpar} study node-level DP mechanism for GNNs that dynamically adjusts privacy budgets based on node influence, achieving stronger privacy guarantees while preserving model performance. 
    \item \textbf{Edge-DP:} LinkTeller~\cite{wu2022linkteller} train GNN models with DP to guarantee for graph edges by adding a small noise to hide each individual edge. Kolluri et al.~\cite{kolluri2022lpgnet} add Laplace noise sample from $\operatorname{Lap}(0,\frac{1}{\epsilon})$ to each entry in adjacency matrix. Yang et al.~\cite{yang2020secure} inject designed noise to the gradient of a link reconstruction-based graph generation model. Sajadmanesh et al.~\cite{sajadmanesh2024progap}
    \item \textbf{Feature-DP:} Sajadmanesh et al.~\cite{sajadmanesh2021locally} use local differential privacy (LDP) to develop an LDP encoder for node features which are then used to estimate the first layer of GCN. They perturb node label to protect label privacy by using the generalised randomised response mechanism. Xu et al.~\cite{xu2019topology} propose a feature perturbation method that adds calibrated noise to node features before GNN processing while preserving feature correlations important for learning. Bruna et al.~\cite{bruna2013spectral} develop an adaptive feature perturbation mechanism that allocates different privacy budgets to features based on their importance for the learning task. 
    \item \textbf{Aggregation-DP:} The main idea is to integrate DP into the GNN training process by perturbing aggregation functions in GNN models' training process. Sajadmanesh et al.~\cite{sajadmanesh2023gap, sajadmanesh2024progap} add stochastic noise to GNNs' aggregation function to obfuscate the existence of nodes and graph structure (e.g., edges, node's adjacency).
\end{itemize}

\textbf{Different privacy in FL:}
FedGNN can also use DP in the field of federated learning for defense, which includes:
\begin{itemize}
    \item \textbf{Local-DP:} Truex et al.~\cite{truex2019hybrid} implement local DP in federated learning by having clients add calibrated noise to their gradients before transmission, providing strong privacy guarantees regardless of server trustworthiness. Bhowmick et al.~\cite{bhowmick2018protection} develop a local DP mechanism with adaptive noise addition based on contribution measurement, significantly improving utility while maintaining privacy guarantees. Sun et al.~\cite{sun2020ldp} propose a communication-efficient local DP protocol for federated learning that uses correlated noise mechanisms to reduce the privacy cost across multiple training rounds.
    \item \textbf{Server-DP:} Geyer et al.~\cite{geyer2017differentially} develop a client-level DP mechanism that protects entire client contributions through server-side perturbation, effectively addressing user-level privacy concerns in federated settings. Wei et al.~\cite{wei2020federated} propose a server-side DP mechanism with adaptive clipping thresholds based on update distributions, improving model performance under fixed privacy budgets.
\end{itemize}

\FloatBarrier

\subsection{Cryptography secure multi-party computation:} Researchers have developed cryptograph-based technologies to enable the computation of models, data, or knowledge in an encrypted environment without sacrificing privacy.
\begin{itemize}
    \item \textbf{Secure model aggregation:} Bonawitz et al.~\cite{bonawitz2017practical} propose a communication-efficient secure aggregation protocol for federated learning, allowing clients to securely aggregate their model updates with formal privacy guarantees even if some clients drop out. Research~\cite{jiang2020federated,jiang2022federated} develop a secure aggregation protocol specifically for GNN models that handles the unique challenges of aggregating graph neural network parameters while preventing inference attacks. Kadhe et al.~\cite{kadhe2020fastsecagg} introduce a lightweight secure aggregation scheme using threshold homomorphic encryption, significantly reducing communication overhead while maintaining security guarantees.
    \item \textbf{Data encryption:} Protects raw data while allowing computations on encrypted values. Gilad-Bachrach et al.~\cite{gilad2016cryptonets} implement CryptoNets, allowing neural networks to be applied to encrypted data, enabling privacy-preserving predictions without decryption. This approach has been extended to graph neural networks by Chen et al.~\cite{wang2023secgnn}, who develop encrypted message passing algorithms for privacy-preserving GNN inference. 
    \item \textbf{Secure multi-party computation:} He et al.~\cite{he2020fedml} develop FedML, a secure multi-party computation framework for privacy-preserving machine learning that enables training neural networks on jointly held data, which implement secure message passing protocols for cross-client GNN training. Knott et al.~\cite{knott2021crypten} propose an efficient three-party computation protocol specifically optimised for neural network training, reducing communication overhead by orders of magnitude compared to traditional MPC approaches.
\end{itemize}

Traditional differential privacy faces great challenges when applied to graph data, so researchers have proposed a variety of differential privacy variants designed specifically for graph structures~\cite{mueller2022sok,lin2022towards}. Node differential privacy~\cite{daigavane2021node,xiang2024preserving,zhang2024dpar,olatunji2021releasing} protects the privacy of node additions or deletions, while edge differential privacy~\cite{sajadmanesh2023gap} focuses on the protection of edge relationships. These methods are usually implemented by adding carefully calibrated noise to the graph structure or aggregation process.

For FedGNN, structure-aware differential privacy pays special attention to cross-client edges and boundary nodes. For example, Wu et al.~\cite{wu2021fedgnn} proposed boundary-aware differential privacy (Boundary-aware DP), which allocates different privacy budgets according to the centrality of nodes in the graph and cross-edge connections. Qiu et al.~\cite{qiu2022privacy}

This method can provide stronger protection for the most vulnerable boundary nodes while maintaining key structural information.

However, structural differential privacy still faces problems such as large utility loss and high computational overhead in FedGNN. Future research needs to develop adaptive privacy budget allocation mechanisms that can adapt to the characteristics of graph structures, as well as more efficient noise injection algorithms.

\section{Conclusion}
Federated Graph Neural Networks (FedGNNs) is an innovative framework that combines distributed learning and graph data analysis, and achieves collaborative learning of cross-organisational graph data while protecting privacy. We systematically analyse the privacy challenges in FedGNN, revealing how graph structure dependencies, message passing mechanisms, homogeneity principles, and meta-path heterogeneous GNNs evolve in FL settings and induce new privacy risks. We found these privacy issues are not a simple extension of the problems in traditional GNNs or FL, but a qualitative change caused by the interaction of the GNN and FL. We discuss a client-side and server-side threats on privacy evolve from GNNs to FedGNNs.

\bibliographystyle{IEEEtran}
\bibliography{reference.bib}
\vfill
\end{document}